\documentclass[prl,twocolumn,superscriptaddress,nofootinbib,floatfix]{revtex4-2}
\usepackage{amsmath,amssymb,graphicx,float}
\usepackage[colorlinks=true,linkcolor=blue,urlcolor=blue,citecolor=blue]{hyperref}

\newcommand{\gppn}{\gamma_{\rm PPN}}
\newcommand{\bppn}{\beta_{\rm PPN}}
\newcommand{\vphi}{\boldsymbol\phi}
\newcommand{\mv}{\boldsymbol m}
\newcommand{\Kk}{\mathcal K}
\newcommand{\heading}[1]{\textit{#1}---}

\begin{document}

\title{Gaussian-process constraints on the metric of Sgr A* from its shadow to its stars}

\author{Herzallah Alharazin}
\author{Julia Yu.~Panteleeva}
\affiliation{Institut f\"ur Theoretische Physik II, Ruhr-Universit\"at Bochum, D-44780 Bochum, Germany}

\date{\today}

\begin{abstract}
The shadow of Sgr~A* and its stars' orbits probe the spacetime metric at distances a thousand times apart. We link them with a Gaussian-process prior over metrics tied to no single class. The data fix $g_{tt}$ from the light ring to the stars, cap the horizon at $2.2M$, and predict the flares' orbit. A prior three times freer than known black holes widens the ranges less than twofold. The radial metric, frame dragging, quadrupole and $\gppn$ stay largely unconstrained. Kerr is favored by only 1.8 to 1; present errors allow at most 2.6 to 1. Errors four times smaller would tell it from a moderate charge.
\end{abstract}

\maketitle

\heading{Introduction}In general relativity a black hole is the simplest macroscopic object:~outside its horizon, a mass and a spin fix the Kerr metric completely~\cite{Kerr:1963ud,Israel:1967wq,Carter:1971zc,Robinson:1975bv}.
Whether astrophysical black holes are this simple is for observation to decide~\cite{Cardoso:2019rvt}, and gravitational waves now put the question to merging stellar-mass black holes~\cite{LIGOScientific:2025rid}.
Among supermassive ones Sgr~A*, the black hole of four million solar masses at the center of our Galaxy, stands out in that its field has been sampled at two different depths.
Stars have been followed around it for three decades~\cite{Ghez:2008ms,Gillessen:2017jxc,GRAVITY:2021xju}. The star S2 comes within about 3000 gravitational radii, where its gravitational redshift~\cite{GRAVITY:2018ofz,Do:2019txf} and the relativistic advance of its pericenter~\cite{GRAVITY:2020gka,GRAVITY:2024tth} have been measured.
A thousand times closer, the Event Horizon Telescope has imaged the shadow~\cite{EventHorizonTelescope:2022wkp}, whose size is set by photons orbiting at about three gravitational radii, the light ring, and matches the Kerr prediction to about $10\,\%$~\cite{EventHorizonTelescope:2022xqj}.

What links the shadow to the stars is the spacetime metric, and so far it has been supplied by assumption:~an exact solution that carries one extra parameter (a charge, a regular core)~\cite{EventHorizonTelescope:2022xqj,Vagnozzi:2022moj,deLaurentis:2022oqa,Navarrete:2026zyu,Bambhaniya:2026slo,Zhao:2026hfl}, or a parametrized deformation of Kerr whose leading coefficients are bounded~\cite{Johannsen:2011dh,Johannsen:2013szh,Rezzolla:2014mua,Konoplya:2016jvv,Johannsen:2015hib,EventHorizonTelescope:2020qrl}.
Analyses that assume no global form constrain the metric near the light ring~\cite{Broderick:2023jfl,Lara:2021zth,DeSimone:2026jqv}, and what the shadow implies farther out rests on theoretical priors~\cite{Volkel:2020xlc}.
Such bounds say how large a chosen deviation may be.
They do not say what is known about the metric.

In this Letter we ask the second question.
Instead of a class of solutions we take a prior over metrics, that is, over functions of the radius:~with probability one half the metric is Kerr, and otherwise it is drawn from a Gaussian process assembled from eight classes of non-Kerr black holes.
The idea comes from the equation of state of neutron stars, where Gaussian processes conditioned on candidate models have replaced parametrizations~\cite{Landry:2018prl,Essick:2019ldf}. Such processes model deviations from general relativity in waveforms~\cite{Pacilio:2025wel}, and our construction here descends from generative models of the proton's gravitational form factors and of neutron-star matter~\cite{Alharazin:2026wfh,Panteleeva:2026zxs}.
An explicit prior can be varied, which separates what the data determine from what the prior supplies.
We find that (i)~the two data fix one component of the metric, $g_{tt}$, from the light ring to the stars and leave the others largely unconstrained; (ii)~they bound the size of the black hole at the Schwarzschild values and predict the orbit of the flares; (iii)~the quadrupole and the post-Newtonian parameter $\gppn$ only seem constrained within the known classes, even all eight together; (iv)~Kerr is favored by 1.8 to 1, and present errors allow at most 2.6 to 1.
The companion paper~\cite{Alharazin:2026bjv} gives the construction and the tests in detail.

\heading{A prior over black holes}We consider stationary, axisymmetric, asymptotically flat black holes that are regular on and outside the horizon and symmetric about the equatorial plane.
Their line element can be written as~\cite{Konoplya:2016jvv}
\begin{equation}
\begin{aligned}
ds^2={}&-\frac{N^2-W^2\sin^2\theta}{K^2}\,dt^2-2Wr\sin^2\theta\,dt\,d\varphi\\
&+K^2r^2\sin^2\theta\,d\varphi^2+S\Big(\frac{B^2}{N^2}\,dr^2+r^2d\theta^2\Big)\,,
\end{aligned}
\label{eq:metric}
\end{equation}
with $S=1+a^2\cos^2\theta/r^2$, the spin $a$, and four functions $N$, $B$, $W$ and $K$ of $r$ and $\theta$. We use $G=c=1$ and denote the mass by $M$.
To order $\cos^2\theta$, a metric depends on five constants (the horizon radius $r_h$, the spin, the coefficient $\chi$ of the term $\chi/r^2$ of $-g_{tt}$, $\gppn$, and the deviation $\delta_Q$ of the quadrupole from its Kerr value) and six functions of the compact radius $x=1-r_h/r$.
Sampled at 32 Chebyshev nodes, it is a vector $\vphi$ of 197 numbers, in which the Kerr metrics form a single line.

Eight classes of non-Kerr black holes are of this form:~Kerr--Newman~\cite{Newman:1965my}, tidal-charge~\cite{Dadhich:2000am,Aliev:2005bi}, Bardeen~\cite{Bardeen:1968}, Hayward~\cite{Hayward:2005gi} and Kerr--Sen~\cite{Sen:1992ua} black holes, the Kerr line element with a free mass function~\cite{Gurses:1975vu,Rezzolla:2014mua}, the Johannsen metric~\cite{Johannsen:2013szh}, and Eq.~(\ref{eq:metric}) with all its functions free~\cite{Konoplya:2016jvv}.
The parameters of a class are uniform on their admissible ranges or, where these are unbounded, on deviations of order one in units of $M$. Class $i$ then has a mean $\mv_i$ and a covariance $\Kk_i$ in the space of $\vphi$.
The non-Kerr part of the prior is the Gaussian process~\cite{Rasmussen:2006}
\begin{equation}
\begin{aligned}
P_{\rm GP}&=\mathcal N(\mv_{\rm K},\bar\Kk)\,,\\
\bar\Kk&=\frac18\sum_{i=1}^{8}\big[\Kk_i+(\mv_i-\bar\mv)(\mv_i-\bar\mv)^{\top}\big]\,,
\end{aligned}
\label{eq:gp}
\end{equation}
whose kernel $\bar\Kk$ is the covariance of the eight classes taken together ($\bar\mv$ is their mean) and whose mean $\mv_{\rm K}$ is moved onto Kerr, so that a draw deviates from Kerr in either direction equally often.
A draw strays from Kerr as far as the classes do and inherits their correlations between radii and between metric components, but it blends all eight and is a member of none.
Given the classes, the kernel has no free parameter. Of its 47 directions, six carry $90\,\%$ of the variance.
The prior is
\begin{equation}
P_0=\tfrac12\,P_{\rm Kerr}+\tfrac12\,P_{\rm GP}\,,
\label{eq:prior}
\end{equation}
with $P_{\rm Kerr}$ the Kerr metrics with $a$ uniform in $[0,M)$.
We draw 5000 metrics from each part, the Kerr and the non-Kerr draws.

\begin{figure}[t]
\includegraphics[width=\columnwidth]{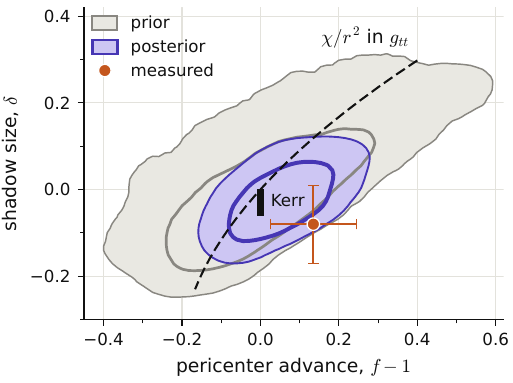}
\caption{The non-Kerr draws in the plane of the two observables:~$68\,\%$ and $95\,\%$ contours of the prior (gray) and of the posterior (violet). Bar:~the Kerr draws, all at $f=1$. Point:~measured values. Dashed:~a non-rotating black hole that deviates only by a term $\chi/r^2$ in $g_{tt}$, such as a charge.}
\label{fig:plane}
\end{figure}

\heading{Two data}Every draw predicts both observables.
At the stars it acts through its far field, which multiplies the pericenter advance of every star by $f=(2+2\gppn-\bppn)/3=1+(\gppn-1)/3-\chi/6M^2$ relative to Schwarzschild~\cite{Will:2014kxa}. The orbits of S2, S29, S38 and S55 give $\hat f=1.135\pm0.110$~\cite{GRAVITY:2024tth}.
At the light ring we trace rays through the metric of the draw and obtain $\delta$, the fractional excess of its shadow diameter over the Schwarzschild one for the same mass, measured as $\hat\delta=-0.08\pm0.09$~\cite{EventHorizonTelescope:2022xqj}.
The Kerr draws have $f=1$ and, averaged over the inclination, $-0.06\le\delta\le0$.
Draw $n$ receives as its weight the likelihood of the two data,
\begin{equation}
w_n\propto e^{-(f_n-\hat f)^2/2\sigma_f^2}\int_0^1\!d\mu\;e^{-[\delta_n(\mu)-\hat\delta]^2/2\sigma_\delta^2}\,,
\label{eq:weight}
\end{equation}
where $\mu$ is the cosine of the unknown inclination of the symmetry axis.
Weighted in this way, the draws sample the posterior (Fig.~\ref{fig:plane}). The Kerr draws together carry the posterior probability of Kerr, and the ratio $Z$ of the mean weight of a Kerr draw to that of a non-Kerr draw is the evidence ratio.
Both data are ratios to Schwarzschild, so neither the mass nor the distance of Sgr~A* enters. Appendix~A lists our assumptions.
To see what depends on the prior, we repeat the analysis with the Gaussian process half and twice as wide ($\bar\Kk\to s^2\bar\Kk$ with $s=0.5$ and 2), with the classes themselves in its place (625 metrics drawn from each), and with freedom beyond the classes added to the kernel (Appendices~B and~D).

\begin{figure*}[t]
\includegraphics[width=\textwidth]{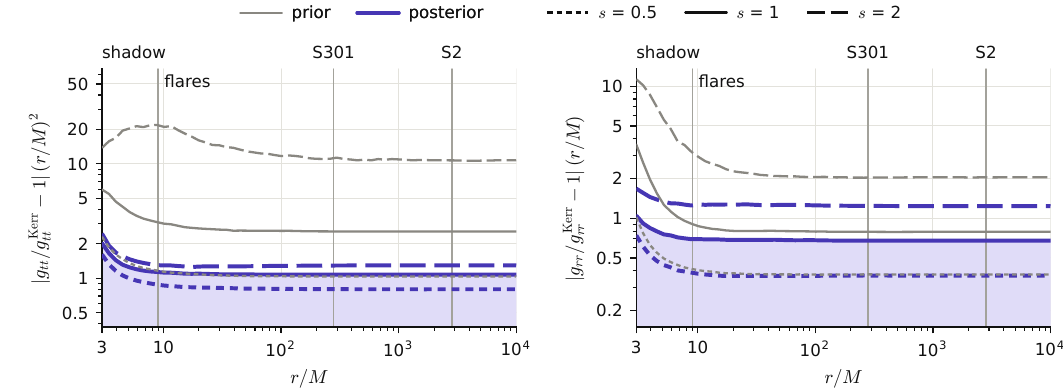}
\caption{How far the metric can be from Kerr:~the deviation that $95\,\%$ of the non-Kerr draws do not exceed (equator; relative to the Kerr metric of the same mass and spin), in the prior (thin gray lines) and in the posterior (thick violet lines; shaded for $s=1$), for three widths $s$ of the Gaussian process. The deviations are multiplied by the power of $r$ with which they fall. At large $r$, the curves give $|\chi|/M^2$ (left) and $2|\gppn-1|$ (right). Vertical lines:~radii of the shadow and of the flares, pericenters of the stars S301 and S2.}
\label{fig:metric}
\end{figure*}

\heading{The metric}If the metric of Sgr~A* is not Kerr, how far from Kerr can it be?
Figure~\ref{fig:metric} answers for $g_{tt}$ and $g_{rr}$ on the equator, each non-Kerr draw compared with the Kerr metric of its mass and spin.
For $g_{tt}$ the $95\,\%$ range shrinks from $(-86,+29)\,\%$ to $(-25,+20)\,\%$ at $r=3M$, and to $(-1.3,+0.9)\,\%$ at $10M$ and about one part in $10^4$ at $100M$. Figure~\ref{fig:metric} (left) shows the magnitude of the deviation that $95\,\%$ of the non-Kerr draws do not exceed, multiplied by $(r/M)^2$.
These numbers are set by the data:~changing the width of the prior fourfold changes the prior range of $g_{tt}$ at $10M$ by more than an order of magnitude, but the posterior range less than twofold (Fig.~\ref{fig:metric}, left).

The reason is that both data bear on $g_{tt}$.
For a spherically symmetric metric the size of the shadow is set by $g_{tt}$ at the light ring and does not depend on $g_{rr}$~\cite{EventHorizonTelescope:2020qrl,Broderick:2023jfl}.
The advance measures $f$, in which $\chi$ belongs to $g_{tt}$ and $\gppn$ to $g_{rr}$. The term in $\gppn$ is the smaller one unless $\gppn$ deviates from one far more than in any of the classes, so that $f$ mainly measures $\chi$, and $|\chi|<1.1M^2$.
Since the deviation of $g_{tt}$ from Kerr falls as $\chi/r^2$ far out, the stars fix it there and the shadow at the light ring. In between, it is carried by the smoothness that the kernel inherits from the classes.
Freedom beyond the classes tests that smoothness. Adding as much freedom as the classes have hardly moves the ranges of $g_{tt}$, and adding three times as much widens them by less than half.
With class members as mock truths, the true $g_{tt}$ is recovered (Appendix~C).

The radial component $g_{rr}=SB^2/N^2$ is therefore constrained only near the black hole, where $N^2$ dominates it.
Beyond about $10M$ it follows the prior:~its posterior range at $10M$ is $(-2.9,+4.4)\,\%$, $(-4.7,+7.9)\,\%$ and $(-7.3,+14.7)\,\%$ for $s=0.5$, 1 and 2 (Fig.~\ref{fig:metric}, right).
So does frame dragging. At $10M$, the $g_{t\varphi}$ of a draw is that of a Kerr metric whose spin differs from the draw's own by $(-0.03,+0.05)M$ for $s=1$, and by $(-0.02,+0.03)M$ and $(-0.05,+0.08)M$ for $s=0.5$ and 2.

\heading{The size of the black hole}A metric whose $g_{tt}$ is known has properties that neither datum measures.
Table~\ref{tab:size} lists the largest values that the horizon, the light ring and the innermost stable circular orbit (ISCO) may have.
The horizon cannot have an areal radius $R_{\rm H}$ above $2.2M$. This bound comes mainly from the shadow, which alone gives $2.3M$, while the advance alone gives $2.8M$.
For static, spherical black holes whose matter obeys energy conditions, the horizon, the light ring and the shadow are largest for Schwarzschild~\cite{Lu:2019zxb,Vertogradov:2026lno}, and the shadow radius is at least $(3\sqrt3/2)R_{\rm H}$~\cite{Hod:2026jtr}, so that the measured shadow gives $R_{\rm H}\lesssim2.2M$ as well.
Our bound puts the smoothness of the prior in the place of these conditions. Without it, a horizon moved outwards inside the light ring would change neither datum.
The bound is stable against the width of the prior (the entries of Table~\ref{tab:size} move by at most $7\,\%$, while the prior value for the horizon moves from $2.3M$ to over $10M$) and against freedom beyond the classes:~it stays below $2.4M$ for up to three times their spread and reaches $2.7M$ for ten times (Appendix~D).
The co-rotating light ring ends at the Schwarzschild value as well.
The ISCO depends on derivatives of $g_{tt}$ and is the most fragile (Appendix~D):~unless the added freedom is three times that of the classes on short radial scales, hot spots circling in 45 to 70~min~\cite{Abuter:2018uum,GRAVITY:2023avo,Yfantis:2024eab} orbit outside the co-rotating ISCO, Kerr or not.

\begin{table}[b]
\caption{Largest sizes of the black hole:~$97.5\,\%$ points of the non-Kerr draws (lengths in $M$, period in minutes). Light ring and ISCO are the co-rotating ones, with their circumferential radii; $b$ is the impact parameter of the light ring. Last three columns:~the posterior for $s=0.5$ and 2 and for the classes themselves.}
\label{tab:size}
\begin{ruledtabular}
\begin{tabular}{lcccccc}
 & Schw. & Prior & Post. & $s=0.5$ & $s=2$ & Classes \\
\hline
Horizon & 2 & 3.12 & 2.22 & 2.19 & 2.28 & 2.21 \\
Light ring & 3 & 4.10 & 3.00 & 2.91 & 3.03 & 3.01 \\
\quad $b$ & 5.20 & 6.07 & 5.16 & 4.96 & 5.07 & 5.15 \\
ISCO & 6 & 7.88 & 5.96 & 5.63 & 5.82 & 5.94 \\
\quad period & 32.6 & 43.3 & 31.7 & 29.6 & 30.7 & 31.9 \\
\end{tabular}
\end{ruledtabular}
\end{table}

\begin{figure*}[t]
\includegraphics[width=\textwidth]{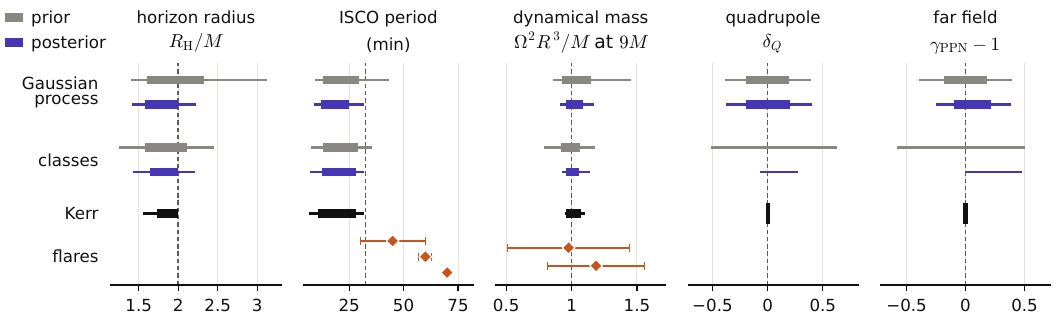}
\caption{Central $68\,\%$ (thick) and $95\,\%$ (thin) ranges in the prior (gray) and in the posterior (violet), for the non-Kerr draws of the Gaussian process and for the members of the eight classes themselves; black:~the Kerr draws (posterior). Dashed lines:~Schwarzschild (first three panels) and Kerr. Diamonds:~periods of hot spots~\cite{Abuter:2018uum,GRAVITY:2023avo,Yfantis:2024eab} and masses from the flares~\cite{GRAVITY:2023avo}.}
\label{fig:size}
\end{figure*}

\heading{A prediction:~the flares}The hot spots offer a test, since they orbit at about $9M$~\cite{GRAVITY:2023avo}, between the radii of the two data, and were not used.
For a circular equatorial geodesic of circumferential radius $R$ and frequency $\Omega$ the dynamical mass $\Omega^2R^3$, in units of the mass seen by the stars, is one for a Schwarzschild black hole.
At $9M$ the posterior places it between 0.91 and 1.17 if the metric is not Kerr and between 0.95 and 1.10 if it is, where the spin and the unknown sense of the orbit set the range. In the non-Kerr case, the shadow fixes the upper end and the advance the lower one (Fig.~\ref{fig:size}), and for half or twice the width of the prior the ends move by less than 0.03.
The masses measured from the flares, $(4.2\pm2.0)$ and $(5.1\pm1.6)\times10^6M_\odot$~\cite{GRAVITY:2023avo}, are $0.98\pm0.47$ and $1.19\pm0.37$ in these units.
The prediction agrees with them and is three to four times sharper; better astrometry can test it.
A hot spot on such an orbit exceeds the Keplerian velocity by at most $8\,\%$ at $9M$ and $6\,\%$ at $12M$. The super-Keplerian motion, about 1.3 times Keplerian, inferred in Ref.~\cite{Yfantis:2024eab} therefore cannot be attributed to the metric.

\heading{What the classes assume}The data are silent on other properties, and here the choice of the alternatives matters.
In the Gaussian process $\bppn-1$ narrows from $(-1.71,+0.99)$ to $(-0.72,+0.64)$, because the advance measures $2\gppn-\bppn$, but $\gppn-1$ narrows only from $(-0.39,+0.40)$ to $(-0.25,+0.39)$, and the quadrupole keeps its prior range, $-0.38<\delta_Q<0.41$.
If instead the alternatives are the members of the eight classes taken together, $\delta_Q$ collapses from $(-0.51,+0.63)$ to $(-0.07,+0.28)$ and $\gppn-1$ loses its negative half (Fig.~\ref{fig:size}).
No datum does this.
Seven of the eight classes have $\gppn=1$ and $\delta_Q=0$ by construction; the eighth is disfavored by the data, and as it loses weight the spread of the two quantities goes with it.
Of the classes the Gaussian process retains nothing but their covariance, and there $\delta_Q$ is uncorrelated with either observable.
The similar mechanism tightens the equation of state of neutron stars inferred with parametric models~\cite{Legred:2022pyp}.
A bound derived inside the known classes is therefore part measurement and part assumption, and only a prior that can be varied tells the two apart.
Measuring the quadrupole takes a much tighter orbit than that of S2~\cite{Will:2007pp,Psaltis:2015uza}.

\heading{Is it Kerr?}After the weighting, Kerr holds $0.644\pm0.004$ of the probability instead of 0.50. The evidence ratio is $Z=1.81\pm0.03$, barely worth a mention on the usual scale~\cite{Kass:1995loi} and in line with comparisons of exact solutions, which find no significant preference~\cite{Navarrete:2026zyu,Bambhaniya:2026slo}.
First, the data limit this number.
With this prior no pair of measured values with the present errors could yield more than 0.72, a ratio of 2.6, because many non-Kerr metrics share the $f$ and $\delta$ of Kerr. A moderately charged or a regular black hole would have produced almost the probability that is observed.
What the data establish is the absence of a large deviation, not the presence of Kerr.
Second, the two data are worth more together than apart:~$Z$ is 1.18 for the advance alone and 1.36 for the shadow alone, but 1.81 for both, more than their product.
In the non-Kerr part of the prior, advance and shadow rise and fall together (correlation 0.71), as they do for a term $\chi/r^2$ alone (dashed line in Fig.~\ref{fig:plane}).
The measured values lie across this trend, $\hat f>1$ and $\hat\delta<0$, so that a non-Kerr metric that fits one datum tends to miss the other.
Third, $Z$ depends on the width of the prior, as any evidence must:~it is 1.3 and 3.3 for half and twice the width, because a broader prior puts more of its weight on metrics that the data exclude.
It depends on little else:~leaving out any one class gives 1.7 to 1.9, as does added freedom up to three times that of the classes (Appendix~D), and the classes themselves give 1.4.

\heading{What will decide}Errors four times smaller would separate Kerr from moderate deviations.
For the advance, mock observations project that $\sigma_f$ stays near 0.08 until the pericenter passage of S2 in 2034 and falls to 0.017 by 2040~\cite{GRAVITY:2024tth}. A measurement centered on Kerr would then raise $Z$ to 2.5 and to 10.
The data could also turn against Kerr:~if the present central values persisted with both errors halved, $Z$ would fall to 0.5.
The redshifts of the stars do not yet distinguish the draws, which differ by about 1~km\,s$^{-1}$ at the pericenter of S2. This difference grows as the $-3/2$ power of the pericenter distance and reaches about 30~km\,s$^{-1}$ for S301, the recently discovered star that passes ten times closer~\cite{Dayem:2026ktt}.
At the other end, space interferometry aims at the photon ring itself~\cite{Johnson:2024ttr}.
The draws are computed once, and a new datum is one more factor in Eq.~(\ref{eq:weight}).

\heading{Conclusions}One image and three decades of stellar orbits, taken together without committing to a family of black holes, determine a single function of the spacetime of Sgr~A*, $g_{tt}$, from the light ring out to the stars. With it, they limit how large the black hole can be:~no larger than a Schwarzschild black hole of the same mass, to within $11\,\%$.
They predict the orbit of the flares, which neither of them saw, more sharply than measured so far.
On everything else (the radial metric beyond a few horizon radii, the dragging of frames, the quadrupole), the two data are silent, and bounds on these quantities that come out of the known classes are statements about the classes.
Our prior is not free of assumptions either:~from the eight classes behind it, it inherits how smoothly a deviation from Kerr may vary with the radius.
But it commits to none of them and can be varied, and varying it tells the two kinds of statement apart. When it is made three times freer than the known black holes, our ranges widen less than twofold.
We know how clocks run around Sgr~A*, but not yet how rulers are stretched or how space is dragged along.
Kerr has passed the test that the data can set today, and that test is a weak one.
What decides the question is on its way:~the next pericenter of S2, the star S301, and sharper images of the ring will each weight the same draws again, and the answer will be either Kerr with real evidence or the first measured departure from it.

\begin{acknowledgments}
The authors thank Evgeny Epelbaum for his comments on the manuscript and are grateful to Jambul Gegelia for insightful discussions during the initial stages of this project.
\end{acknowledgments}

\heading{Data availability}The code and the data that support the findings of this Letter are openly available~\cite{Alharazin:2026code}.~The initial version of the code was written using Claude (Fable 5.2).~H.A. and J.~Yu.~P. subsequently reviewed and revised the code, producing the final version used to obtain all the results presented in this paper.

\clearpage
\onecolumngrid
\begin{center}\textbf{End Matter}\end{center}
\twocolumngrid

\heading{Appendix A:~Assumptions behind the two likelihoods}The advance enters through the factor $f_{\rm SP}$ that Ref.~\cite{GRAVITY:2024tth} fits to the orbits with a model without extended mass. We identify $f_{\rm SP}$ with $f$, which neglects the orbit-periodic terms, the frame dragging (at most $3\,\%$ of the advance of S2) and the quadrupole.
The shadow enters through the size that Ref.~\cite{EventHorizonTelescope:2022xqj} infers from the bright ring with a calibration on synthetic images, Kerr and non-Kerr alike. We assume, as is done there, that the calibration holds for every metric with a shadow~\cite{Younsi:2021dxe}.
Such calibrations rest on assumptions about the emission and have been questioned~\cite{Gralla:2020pra}. A measurement of the photon ring itself~\cite{Johnson:2024ttr} would largely avoid them.
The direction of the symmetry axis is taken as isotropic, and the two data as independent.
With the mass-to-distance ratio from the Keck orbits, or with the earlier advance of S2 alone~\cite{GRAVITY:2020gka}, the evidence ratio is 1.75 instead of 1.81.

\heading{Appendix B:~Dependence on the prior}Table~\ref{tab:prior} collects the evidence ratio and the probability of Kerr for the variants of the prior.
Among the variants of the Gaussian process in the table, only its width changes these two numbers by more than $10\,\%$.
For another prior probability $p$ of Kerr, $P({\rm Kerr}\,|\,{\rm data})=pZ/(pZ+1-p)$ with the evidence ratio $Z$ of the table.

\begin{table}[H]
\caption{Evidence ratio $Z$ of Kerr against the non-Kerr part of the prior, and probability of Kerr for $p=1/2$, for variants of the prior.}
\label{tab:prior}
\begin{ruledtabular}
\begin{tabular}{lcc}
Prior & $Z$ & $P({\rm Kerr}\,|\,{\rm data})$ \\
\hline
This Letter & 1.81 & 0.64 \\
Width $\times\,0.5$ & 1.27 & 0.56 \\
Width $\times\,2$ & 3.28 & 0.77 \\
One class left out & 1.66--1.89 & 0.62--0.65 \\
Mean of the classes, not on Kerr & 1.94 & 0.66 \\
Classes themselves & 1.43 & 0.59 \\
\end{tabular}
\end{ruledtabular}
\end{table}

\heading{Appendix C:~Recovery of known metrics}Class members are not draws of the Gaussian process, so they can serve as mock truths.
With their own $f$ and $\delta$ as the data, the $95\,\%$ posterior range contained the true $g_{tt}$ at $3M$ and at $10M$ for all four members tested, at the present errors and at errors smaller by factors of two and four, and for $98\,\%$ and $97\,\%$ of 288 members at the present errors.

\heading{Appendix D:~Freedom beyond the classes}The kernel ties one radius to another as tightly as the classes do:~for each of the six functions of the metric two or three directions carry $99\,\%$ of the variance, and the values at $3M$ and at $10M$ of the function that shapes $g_{tt}$ are correlated at 0.97.
Scaling the kernel does not change this.
We therefore add to $\bar\Kk$, for each function $F$, the part $(\lambda s_F)^2\exp[-(x-x')^2/2\ell^2]$, where $s_F$ is the spread that the classes give $F$. This part is correlated with no other function and no constant, and beyond the length $\ell$ with no other radius. The five constants keep their prior, which the width test already varies.
Table~\ref{tab:free} gives the results for 5000 draws of each setting.
With as much freedom again as the classes have ($\lambda=1$), and with three times as much if it is smooth ($\ell=0.5$), the ranges of $g_{tt}$, the bound on the horizon and the prediction for the flares change by less than a quarter. With three times as much on short scales ($\ell=0.1$) they widen by at most three quarters.
With ten times as much, the ranges of $g_{tt}$ inside $10M$ widen more than threefold and the bound on the horizon rises to $2.7M$, while beyond $30M$, where the stars fix $g_{tt}$, they widen by less than $70\,\%$.
The ISCO, which depends on derivatives of $g_{tt}$, is the most sensitive:~its period stays at $33$~min for smooth freedom ($\lambda=3$, $\ell=0.5$), but reaches $40$~min for $\lambda=1$ and $58$~min for $\lambda=3$ on short scales, so that the hot spots, at 45 to 70~min, stay outside the co-rotating ISCO unless such freedom is three times that of the classes.
In a second test, metrics drawn from these enlarged priors served as the truth, with their own $f$ and $\delta$ as the data, as in Appendix~C:~the $95\,\%$ ranges obtained with the prior of this Letter contained the true $g_{tt}$ between $3M$ and $100M$ and the true horizon radius in at least $92\,\%$ of the cases for $\lambda\le3$ (98 to $100\,\%$ for draws of our prior itself) and in 40 to $84\,\%$ for $\lambda=10$. For the ISCO period the shares are $86\,\%$ for $\lambda=1$, $90\,\%$ for smooth freedom and $56\,\%$ for $\lambda=3$ on short scales.
A metric that leaves Kerr only between the two data (we tried $g_{tt}$ changed by $5\,\%$ around $10M$) or only inside the light ring (a horizon at $2.6M$ with the Schwarzschild metric outside $3M$) changes neither datum and lies outside our ranges. It needs values of the function that shapes $g_{tt}$ 43 and 18 times its spread in the classes.

\begin{table}[H]
\caption{Freedom beyond the classes (Appendix~D):~the non-Kerr draws when the kernel is enlarged by $\lambda$ times the spread of the classes with the correlation length $\ell$ in $x$. Widths of the $95\,\%$ posterior ranges of $g_{tt}/g_{tt}^{\rm Kerr}-1$ and of $\Omega^2R^3$ at $9M$ (co-rotating orbit), in units of those for the prior of this Letter; $97.5\,\%$ points of the horizon, of the co-rotating light ring and of the ISCO period, taken as that of the orbit outside of which all circular orbits are stable; evidence ratio $Z$.}
\label{tab:free}
\begin{ruledtabular}
\begin{tabular}{lccccc}
$(\lambda,\ell)$ & Letter & $(1,0.1)$ & $(3,0.5)$ & $(3,0.1)$ & $(10,0.1)$ \\
\hline
Width, $g_{tt}$ at $3M$ & 1 & 1.07 & 1.16 & 1.38 & 3.09 \\
Width, $g_{tt}$ at $10M$ & 1 & 1.00 & 1.13 & 1.26 & 3.26 \\
Width, $g_{tt}$ at $100M$ & 1 & 0.99 & 1.07 & 1.07 & 1.34 \\
Width, flare mass & 1 & 1.06 & 1.22 & 1.71 & 6.36 \\
Horizon ($M$) & 2.22 & 2.26 & 2.34 & 2.36 & 2.71 \\
Light ring ($M$) & 3.00 & 3.11 & 3.11 & 3.59 & 6.52 \\
ISCO period (min) & 31.7 & 39.9 & 32.7 & 57.7 & 164 \\
$Z$ & 1.81 & 1.83 & 1.89 & 1.72 & 2.38 \\
\end{tabular}
\end{ruledtabular}
\end{table}

\end{document}